\documentclass[acmsmall,screen,nonacm]{acmart}

\acmDOI{}
\acmISBN{}
\usepackage{amsmath}
\usepackage{graphicx}
\usepackage{booktabs}
\usepackage{array}
\usepackage{tabularx}
\usepackage{wrapfig}
\usepackage{tikz}
\usetikzlibrary{arrows.meta,positioning,fit,calc}
\usepackage[most]{tcolorbox}
\newcommand{\vfail}{\textsc{fail}}
\newcommand{\vwarn}{\textsc{warn}}
\newcommand{\vpass}{\textsc{pass}}
\newcommand{\vskp}{\textsc{skip}}
\newcommand{\vund}{\textsc{undecided}}
\newcommand{\orc}[1]{\texttt{#1}}
\newcommand{\mHa}{\,mHa}
\newcommand{\Ha}{\,Ha}
\newtcolorbox{answerbox}{enhanced, breakable=false, colback=blue!6, colframe=blue!55!black, boxrule=0pt, leftrule=2.2pt, arc=0pt, outer arc=0pt, left=4pt, right=4pt, top=3pt, bottom=3pt, fontupper=\small}

\newboolean{showcomments}
\setboolean{showcomments}{true}         
\ifthenelse{\boolean{showcomments}}
  {\newcommand{\nb}[2]{
  \fbox{\bfseries\sffamily\scriptsize#1}
     {\sf\small$\blacktriangleright$\textit{\textcolor{red}{#2}}$\blacktriangleleft$}
   }
  }
  {\newcommand{\nb}[2]{}
   
  }

\begin{document}

\title[From Variational Quantum Eigensolver Theory 
to Runtime Test Oracles: A Testing Framework for Hybrid Quantum--Classical Software]{From Variational Quantum Eigensolver Theory to Runtime Test Oracles: A Testing Framework for Hybrid Quantum--Classical Software}

% \author{Anonymous Author(s)}
% \affiliation{\institution{Anonymous Institution}\country{Anonymous Country}}

\author{Avner Bensoussan}
\orcid{0009-0007-3285-9468}
\affiliation{
 \institution{King's College London}
  \city{London}
 \country{UK}
}
\email{avner.bensoussan@kcl.ac.uk}

\author{Gunel Jahangirova}
\orcid{0000-0002-1423-1083}
\affiliation{
 \institution{King's College London}
  \city{London}
 \country{UK}
}
\email{gunel.jahangirova@kcl.ac.uk}

\author{Mohammad Reza Mousavi}
\orcid{0000-0002-4869-6794}
\affiliation{
 \institution{King's College London}
  \city{London}
 \country{UK}
}
\email{mohammad.mousavi@kcl.ac.uk}

\begin{abstract}
Hybrid quantum--classical (HQC) software must be tested as an
integrated system: its correctness depends on the interaction
between quantum circuits, measurements, classical optimisers,
and their execution throughout an optimisation run. Testing
the quantum circuit or checking only the final objective value
can miss faults in this interaction, even when a result appears
plausible. We present a purpose-built, trace-driven runtime-oracle
framework for testing HQC software as a whole. To our
knowledge, it is the first unified framework to operationalise
a broad set of complementary runtime properties of the HQC
optimisation process; a thin adapter connects it to each
existing program and records the evidence it needs. Seven oracles, organised into four layers, analyse
recorded optimisation traces and execution metadata to assess
trainability, expressibility, sampling adequacy,
parameter sensitivity, optimiser contracts, physical consistency,
and result quality. Each oracle specifies its required evidence
and uses conservative verdicts when observations are incomplete.

We evaluate the framework through fault injection, mutation
analysis, and a study of 15 open-source VQE repositories.
The study exposes practical faults that existing final-output
checks can overlook or fail to explain: circuits whose output
ignores their parameters, insufficient measurement budgets,
silent or premature optimiser termination, and misleading
optimisation traces. We filed 14 reports with the original
repositories and later retracted one; maintainers have fixed
six and promised a fix for a seventh. In one fixed case, a
repository returned correct energies while logging trial
evaluations as if they were optimiser steps. In mutation
analysis, the suite kills 78\% of 164 non-equivalent mutants,
and the oracles that inspect the optimisation process kill 31
that both final-output checking and a specified relational
testing baseline miss.

These findings establish trace-driven runtime oracles as a
testing approach for HQC software that complements
final-output checks: they make failures in the interaction between quantum
and classical components observable, diagnosable, and actionable.
The evaluation does not establish effectiveness on large
instances or noisy quantum hardware.
\end{abstract}



\maketitle

\section{Introduction}

\begin{wrapfigure}{r}{0.45\textwidth}
\centering
\begin{tikzpicture}[font=\scriptsize, box/.style={draw, rounded corners=2pt, align=center, minimum height=7mm, inner sep=2.5pt}, badge/.style={fill=black!72, text=white, font=\tiny\bfseries\sffamily, rounded corners=1.5pt, inner sep=1.3pt}, >={Stealth[length=1.8mm]}]
\node[box, fill=orange!8] (circ) {quantum circuit\par $|\psi(\theta)\rangle$};
\node[box, fill=orange!8, below=4mm of circ] (meas) {measure cost\\$\langle\psi(\theta)|H|\psi(\theta)\rangle$};
\node[draw, dashed, rounded corners=3pt, fit=(circ)(meas), inner sep=3pt, label={[font=\scriptsize, inner sep=1pt]above:quantum device}] (dev) {};
\node[box, fill=blue!6, left=7mm of dev] (opt) {classical\\optimiser};
\draw[->] (opt.north) |- node[pos=0.88, above]{$\theta$} (circ.west);
\draw[->] (circ) -- (meas);
\draw[->] (meas.west) -| node[pos=0.25, below]{cost} (opt.south);
\node[badge, anchor=west] at ([xshift=2.5pt]dev.east |- circ) {L1};
\node[badge, anchor=west] at ([xshift=2.5pt]dev.east |- meas) {L4};
\node[badge, anchor=south west] at ([yshift=1.5pt]opt.north west) {L3};
\path (opt.north) |- node[pos=0.62, above=1pt, badge]{L2} (circ.west);
\end{tikzpicture}
\caption{A VQE optimisation loop. A classical optimiser proposes circuit parameters $\theta$; a quantum device prepares $|\psi(\theta)\rangle$, evaluates the corresponding candidate solution, and returns a cost estimate; the optimiser updates $\theta$ and repeats. The optimisation trace generated across iterations provides the runtime evidence exploited by the oracle framework proposed in this paper. Badges mark where each oracle layer looks: L1 trainability, L2 robustness, L3 execution consistency, L4 domain consistency (Section~\ref{sec:layers}).}
\label{fig:loop}
\Description{A VQE optimisation loop}
\end{wrapfigure}
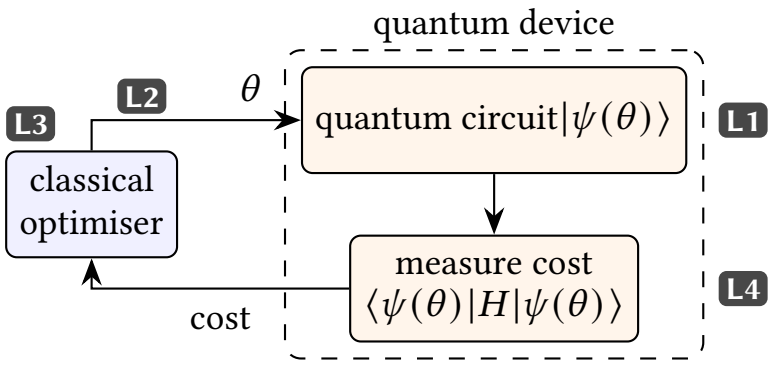

The Variational Quantum Eigensolver (VQE)~\cite{tilly2022vqe} is the most widely used member of the hybrid quantum--classical (HQC) family of software: a classical optimiser repeatedly adjusts the parameters $\theta$ of a quantum circuit (the \emph{ansatz}) to minimise a cost evaluated on a quantum device (Fig.~\ref{fig:loop}). The same loop underlies variational algorithms for optimisation, simulation and machine learning. Our oracles target the loop rather than a domain-specific objective: only one tolerance is domain-specific, and the others apply unchanged to another variational algorithm (Section~\ref{sec:qaoa}).

HQC software is increasingly important and hard to test. Every optimisation step couples a quantum circuit, a classical optimiser, a measurement layer and a fast-moving library stack. It also exhibits a fundamental test-oracle problem~\cite{weyuker1982nontestable,ammann2016testing}: executions are stochastic by design, the optimum is usually unknown, and the single value the optimiser returns hides how it was obtained. A program can return a plausible answer while having converged to the wrong solution or followed an impossible trajectory, and current toolchains offer little support for noticing.

These failures are real and recurrent. An empirical taxonomy of HQC faults~\cite{bensoussan2026taxonomy}, built from repository mining and practitioner interviews, catalogues optimiser stagnation, non-monotone convergence, particle-number leakage and cross-backend disagreement~\cite{zhao2023qmlbugs}. In parallel, a decade of theory explains why variational algorithms fail: vanishing gradients (barren plateaus)~\cite{mcclean2018barren,holmes2022expressibility}, expressibility, trap and sampling-cost limits~\cite{sim2019expressibility,anschuetz2022traps,napp2022barren,wecker2015progress}, noise sensitivity~\cite{depalma2023limitations,rabinovich2024robustness}, inconsistent distributed execution~\cite{cattelan2025parallel}, and intractable instances~\cite{korpas2025undecidable}. Each result implies a property that a correct run should satisfy, yet none is available to developers as a check they can execute.

This paper addresses this gap by translating documented failure characterisations~\cite{zappin2025hybrid} into executable checks over the evidence exposed by one HQC run. Many of these characterisations are asymptotic, whereas a test observes one finite run, so some yield risk proxies rather than invariants that one trace can confirm. For each oracle we therefore (i) define the observable runtime proxy, (ii) state the threshold and its provenance, and (iii) specify the trace fields required by an adapter. The framework distinguishes a \vfail{} criterion from a \vwarn{} risk band, returns \vskp{} when the required evidence is unavailable, and returns \vund{} only from a separate diagnostic that abstains on instances above a configurable size. For heuristic and statistical oracles, \vfail{} means that the configured operational criterion was crossed; it is not, by itself, a proof that the program is incorrect. Trajectory anomalies are reported separately and do not change oracle verdicts.

Recent work has started to address the testing challenges of
HQC software, but important gaps remain.
Empirical fault taxonomies document real failures, failure-guided
fuzzing explores problematic hybrid configurations, and
symmetry-oriented VQA testing checks domain-specific physical
properties during optimisation. What is still needed is a
reusable testing framework that assesses the broader operational
behaviour of an HQC optimisation process, rather than focusing
on a single fault family, input exploration strategy, or
physical invariant.

We address this need with a trace-driven, multi-layer test-oracle
framework purpose-built for HQC software. To our knowledge, this is the first systematic
operationalisation of a broad set of complementary runtime
properties, grouped into four layers by the stage at which a
hybrid execution can go wrong (trainability, robustness,
execution consistency, and domain consistency), into an oracle
suite that connects to existing programs through adapters and
is evaluated across real open-source VQE repositories.
The contribution is not any individual assertion or access to
intermediate data, which quantum SDKs already provide. It is
the integration of documented runtime proxies, evidence
requirements, threshold provenance, and conservative verdict
semantics into a reusable framework for testing the complete
hybrid optimisation process.

\textbf{Contributions.}
\begin{itemize}
\item A trace-driven framework with seven executable oracles in four layers and a separate structural diagnostic. For each oracle, the paper documents the observable proxy, verdict rule, threshold, and required adapter fields (Section~\ref{sec:arch}, Table~\ref{tab:oracles}).
\item Verdicts graded by strength of evidence: a check either proves a fault (e.g.\ an energy below the exact minimum, which is impossible), compares a physical quantity with a tolerance, or only flags a risk (e.g.\ vanishing gradients). Irregular optimisation traces are reported for inspection but never change a verdict.
\item A two-part fault-injection evaluation on a control pool selected without consulting the oracles: targeted injections test predicate implementation, while threshold-agnostic injections measure detection over a predeclared magnitude range.
\item A mutation study with 16 operators defined before the oracles were run on them, yielding 164 non-equivalent mutants of two small VQE programs. It compares the suite with final-output checking and a specified relational baseline, and identifies 31 mutants killed by process-level checks but missed by both.

\item An empirical study of 15 open-source VQE repositories
that produced 14 upstream reports with runnable reproducers.
Thirteen reports remain standing (one report was retracted
after we traced it to an error in our own adapter); maintainers
fixed six and promised a fix for a seventh.

\item A replication package~\cite{replication} with 60 tests, recorded campaign data, experiment scripts, issue reproducers, and a verifier for the paper's numerical claims.
\end{itemize}

\textbf{Research questions.}
\begin{itemize}
\item \textbf{RQ1 (Detection effectiveness).} Do the oracles implement their predicates (RQ1a), and how does detection depend on fault magnitude when magnitudes are drawn independently of the oracles' thresholds (RQ1b)?
\item \textbf{RQ2 (Practical utility).} Which faults do the oracles reveal in real VQE repositories, and what are their root causes?
\item \textbf{RQ3 (Complementarity).} What does each oracle contribute beyond checking the final output?
\item \textbf{RQ4 (Independent faults and baselines).} How do the oracles fare on faults generated independently of them, compared with output checking and relational testing?
\end{itemize}

\section{Background and Related Work}\label{sec:background}

\subsection{VQE for Software Engineers}

We explain what a VQE computes, how it measures energy, where its Hamiltonian comes from, its ground truth, and natural test inputs.

\textbf{What is computed.} A VQE~\cite{peruzzo_variational_2014} searches for the lowest eigenvalue (the ground-state energy) of a Hermitian matrix $H$, the Hamiltonian, which assigns an energy to each state of the modelled system. It is a weighted sum of Pauli terms, $H=\sum_i c_i P_i$, products of single-qubit Pauli operators that a device can measure. A parameterised circuit (the ansatz) prepares a family of candidate states $|\psi(\theta)\rangle$, and the program minimises their energy $E(\theta)=\langle\psi(\theta)|H|\psi(\theta)\rangle$.

\textbf{How the energy is measured.} On hardware, each $\langle P_i\rangle$ is estimated from repeated measurements (shots), so $E$ carries sampling noise that shrinks as $1/\sqrt{\text{shots}}$. In statevector simulation the energy is exact.

\textbf{Where $H$ comes from.} $H$ depends on the application. VQE's main application is chemistry, where $H$ encodes a molecule. The basis set fixes how finely electron orbitals are represented, and hence the number of qubits: in the minimal STO-3G basis, H$_2$ needs four qubits. Other variational algorithms, such as QAOA~\cite{farhi2014qaoa} for combinatorial optimisation, run the same loop with other Hamiltonians; Section~\ref{sec:qaoa} shows that the domain-agnostic oracles transfer to QAOA unchanged.

\textbf{The ground truth.} For small $H$ the exact ground energy is obtained by diagonalisation (full configuration interaction, FCI). It provides two oracle facts. First, the variational principle: no state can have an energy below the exact minimum, so a reported energy below it signals an evaluation error. Second, the correctness bar: a result within chemical accuracy, 1.6\mHa{} ($\approx$1\,kcal/mol), of FCI is conventionally considered correct~\cite{tilly2022vqe}. As the qubit Hamiltonian also covers states with other electron counts, possibly of lower energy, both facts hold only within the symmetry sector the program targets (e.g.\ a fixed number of electrons), a point that matters in Section~\ref{sec:faults}.

\textbf{Test inputs.} Varying the distance between the two atoms traces a dissociation curve. Sweeping it is a natural input sweep: near equilibrium the problem is easy; stretched bonds are harder for both ansatz and optimiser.

\subsection{The Test-Oracle Problem and Existing Approaches}

HQC software is hard to test for three reasons: runs are
stochastic, the optimum is generally unknown, and the returned
value discards the trajectory (parameters, gradients, evaluation
counts) needed to assess it.

Existing approaches address different aspects of this problem.
Metamorphic~\cite{abreu2022metamorphic,paltenghi2023morphq} and differential testing~\cite{mckeeman_differential_1998,wang2021qdiff} compare related inputs,
executions, or backends; fuzzing~\cite{wang2018quanfuzz,zhang2026failureguided} and property-based testing~\cite{pontolillo2026qucheck}
generate inputs and check program behaviour against coverage
goals or specified properties. These techniques are valuable,
but their usual unit of observation is a circuit or program
execution, or a relation across executions, rather than the
per-iteration progression of a hybrid optimiser--measurement
loop. Our framework targets this additional observation layer.

\textbf{Motivating examples.} Two cases from our study
(Section~\ref{sec:faults}) illustrate what is lost when testing
observes only final outputs or relations among them.

\emph{Misleading traces despite correct energies.} In Aster's VQE benchmark (an open-source repository; link withheld for double-blind review), 15 gradient-based runs end within chemical accuracy of FCI, so any relation over their final energies holds. Yet their logged traces contain steps that raise the energy, because gradient and line-search evaluations were logged alongside the accepted iterates; the maintainers confirmed the cause and fixed it.

\emph{An insufficient shot budget despite a plausible result.} In Quantum-Chemistry-Eigensolver (QCE), \orc{StatisticalQuery} flags the shot budget of all 12 configurations as too small for reliable chemical accuracy, using only the Hamiltonian and the declared budget: no reference and no second run. One run, at 1.95\,\AA, still lands 0.08\mHa{} from FCI, by luck rather than by design. Relations between runs miss this, because all runs share the same precision floor.

Cross-backend differential testing remains complementary: it is how the qiskit--cirq gap in VQEmulti shows up. This distinction concerns the observation target, not an
inherent limitation of property-based testing: a custom property
could be written to inspect an HQC optimisation trace. Our
contribution is to provide reusable, HQC-specific runtime
properties, evidence requirements, and verdict rules for this
observation target.

\textbf{Instrumentation hooks.} The framework is designed to support multiple platforms and to reuse their built-in instrumentation, so that it benefits from future platform improvements: our adapters consume, e.g., Qiskit's VQE callbacks~\cite{qiskitcallbacks} and PennyLane's Tracker~\cite{pennylanetracker} (Section~\ref{sec:ext}). Such hooks record, but issue no verdict. Our contribution is the verdict layer: which property to check, how to measure it on one run, and when a deviation is a failure.

\subsection{Failure Characterisations}

Prior theory and empirical taxonomies identify candidate properties for testing, including trainability, expressibility, sampling cost, noise sensitivity, execution consistency, and problem hardness~\cite{mcclean2018barren,cerezo_cost_2021,holmes2022expressibility,larocca_diagnosing_2022,sim2019expressibility,anschuetz2022traps,napp2022barren,depalma2023limitations,rabinovich2024robustness,wang_noise-induced_2021,cattelan2025parallel,korpas2025undecidable,bittel_training_2021,bensoussan2026taxonomy,zappin2025hybrid}. Section~\ref{sec:related} positions these sources against quantum testing tools.

\section{The Layered Oracle Architecture}\label{sec:arch}

The framework applies seven oracles to a common optimisation record: the per-iteration trace and run metadata that an adapter extracts from one run (Section~\ref{sec:ext}). It groups them by the stage at which an HQC execution can exhibit a problem: (L1) trainability, (L2) robustness, (L3) execution consistency, and (L4) domain consistency. A separate structural diagnostic can abstain on large instances. The oracles report \vpass{}, \vwarn{}, \vfail{}, or \vskp{}; the diagnostic can also report \vund{}. A \vfail{} means that the oracle's configured criterion was crossed. For the gradient, expressibility, sampling and sensitivity proxies, this is a risk signal from one finite run rather than a proof of program incorrectness. The suite reports per-oracle outcomes rather than collapsing them into one correctness verdict. Thresholds are fixed across repository targets: chemical accuracy supplies the chemistry tolerance, and Table~\ref{tab:oracles} lists the numerical thresholds and sampling defaults. They are not asserted to be universal across ans\"atze, Hamiltonians, or hardware; Section~\ref{sec:sens} evaluates their stability. Section~\ref{sec:layers} explains each layer and its oracles, and Section~\ref{sec:ext} how adapters attach new targets.

\begin{table*}[tbp]
\caption{Motivating failure characterisations and the runtime proxies implemented in the replication package. Thresholds are fixed across campaign targets; they are operational defaults, not universal theoretical constants. Prov.: chem. = chemical accuracy~\cite{tilly2022vqe}; num. = numerical precision; contr. = API contract; def. = fixed default evaluated in Section~\ref{sec:sens}; struct. = engineering size cutoff.}
\label{tab:oracles}
\centering\scriptsize
\setlength{\tabcolsep}{2.5pt}
\begin{tabularx}{\textwidth}{@{}>{\raggedright\arraybackslash}p{1.85cm}>{\raggedright\arraybackslash}p{2.6cm}X>{\raggedright\arraybackslash}p{0.75cm}p{0.8cm}@{}}
\toprule
Oracle & Motivation & Implemented runtime proxy and verdict rule & Prov. & Gran.\\
\midrule
\multicolumn{5}{@{}l}{\emph{L1 Trainability}}\\
\orc{Gradient}\allowbreak\orc{Optimization} & Barren-plateau and gradient-suppression results~\cite{mcclean2018barren,holmes2022expressibility} & Let $g_t=\|\nabla E_t\|_2$. \vwarn{} if every $g_t$ in the first half of the trace is below $\max(10^{-6}\,\mathrm{median}(g),10^{-6}\|H\|)$. This is a single-run proxy, not an estimate of ensemble gradient variance. & num. & config.\\
\orc{Expressibility} & Ansatz-state overlap as a coarse expressibility proxy~\cite{sim2019expressibility,holmes2022expressibility} & Mean pairwise fidelity $\bar F$ over 40 random parameter vectors: \vfail{} if $\bar F>0.995$ (at least 3 parameters) or $\bar F<10^{-6}$; \vwarn{} if $\bar F>0.98$ or $\mathrm{Var}(F)<10^{-6}$. This is not a direct Haar-distance test; the low-mean cutoff is not dimension-normalised. & def. & config.\\
\orc{Statistical}\allowbreak\orc{Query} & Sampling budget needed for target precision~\cite{wecker2015progress} & At the final state, $s^2=\sum_i c_i^2(1-\langle P_i\rangle^2)$ and $M_{\rm req}=s^2/\varepsilon^2$, under independent, ungrouped, equal-shot Pauli-term measurements. With $\varepsilon=1.6$\mHa{}, \vfail{} if declared shots $<M_{\rm req}$; \vwarn{} if $<4M_{\rm req}$; \vskp{} for exact evaluation. & chem. & config.\\
\multicolumn{5}{@{}l}{\emph{L2 Robustness}}\\
\orc{Noise}\allowbreak\orc{Robustness} & Local sensitivity of the optimum to parameter perturbation~\cite{rabinovich2024robustness} & $L=P_{95}\{|E(\theta^*+\delta)-E(\theta^*)|/\|\delta\|\}$ over 40 draws $\delta\sim\mathcal{N}(0,10^{-6}I)$; with $\tau=0.05/\sqrt{p+1}$, \vwarn{} if $L/\|H\|>\tau$, \vfail{} if $>2\tau$ on statevector runs (downgraded to \vwarn{} for shot-based runs). Does not simulate a hardware noise channel. & def. & config.\\
\multicolumn{5}{@{}l}{\emph{L3 Execution consistency}}\\
\orc{Execution}\allowbreak\orc{Consistency} & Per-iteration optimiser counter contracts & \vfail{} if an observed iteration has $n_{\rm fev}\leq0$ or $n_{\rm gev}<0$; $n_{\rm gev}=0$ is allowed for gradient-free methods. Circuit-stitching checks are not exercised by any campaign target. & contr. & exec.\\
\multicolumn{5}{@{}l}{\emph{L4 Domain consistency}}\\
\orc{Physics}\allowbreak\orc{Consistency} & Variational bound, particle-number expectation, and circuit equivalence~\cite{tilly2022vqe,yen2019symmetry,guo2021spin} & Per iteration: C1 \vfail{} if $E_t<E_{\min}(H)-10^{-6}$; C2 \vfail{} if $|\langle N\rangle_t-N_e|>10^{-3}$; C3 \vfail{} if process fidelity $<0.99$. Warning bands are $10^{-8}$, $10^{-6}$, and $0.999$, respectively. C2 checks only the first moment, not sector leakage. & num./\allowbreak def. & iter.\\
\quad trajectory heuristic & Non-monotone optimiser traces~\cite{bensoussan2026taxonomy} & Anomaly if $E_t$ exceeds the running best by $>1$\mHa{} after 5 iterations; exact gradient-based runs only; reported separately and never changes an oracle verdict. & def. & iter.\\
\orc{Performance} & Final result relative to a trusted reference & \vfail{} if $|E-E_{\rm ref}|>1.6$\mHa{} for chemistry; otherwise a configured fraction of the spectral width when it can be computed, or of $|E_{\rm ref}|$ when the Hamiltonian is unavailable or too large for the width calculation. The latter fallback is not invariant to energy shifts. & chem. & config.\\
\multicolumn{5}{@{}l}{\emph{Diagnostic}}\\
\orc{Theoretical}\allowbreak\orc{Hardness}\allowbreak\orc{Limits} & Structural screening motivated by hardness results~\cite{korpas2025undecidable,bittel_training_2021} & \vund{} if the declared size exceeds 40 qubits. This is a configurable engineering cutoff, not a theorem-derived complexity boundary. & struct. & diag.\\
\bottomrule
\end{tabularx}
\end{table*}

\subsection{Oracles by Layer}\label{sec:layers}

\textbf{L1 Trainability.} These oracles ask whether the optimisation can make progress: do gradients carry signal, can the ansatz reach different states, and can the shot budget resolve the target precision? \orc{GradientOptimization} returns \vwarn{} when all gradient norms in the first half of the trace fall below $\max(10^{-6}\,\mathrm{median}(g),10^{-6}\|H\|)$. The relative term flags gradients that are tiny compared with the run's own; the floor, relative to $\|H\|$, catches uniformly tiny gradients, which a relative term alone misses (Section~\ref{sec:rq1b}). This is a single-run gradient-suppression proxy; it does not estimate ensemble gradient variance or exponential scaling with qubit count. \orc{Expressibility} samples 40 parameter vectors uniformly from $[-\pi,\pi]^p$ and computes pairwise state fidelities. It uses the mean and variance thresholds in Table~\ref{tab:oracles} to flag gross overlap, e.g.\ an ansatz that prepares nearly the same state for all parameters, rather than to grade expressiveness. The fixed low-mean cutoff suits only instances below about 20 qubits, where Haar-random states still have a mean fidelity above $10^{-6}$. \orc{StatisticalQuery} estimates shots for target precision from per-term variances and the declared budget (Table~\ref{tab:oracles}). It assumes equal numbers of independent shots for ungrouped Pauli terms, ignores covariance from joint measurements and backend-specific allocation, fails below $M_{\mathrm{req}}$, warns below $4M_{\mathrm{req}}$, and skips exact evaluations.

\textbf{L2 Robustness.} This oracle asks whether the reported optimum is stable: at a genuine minimum, a tiny parameter nudge barely changes the energy. \orc{NoiseRobustness} measures this local parameter-perturbation sensitivity, not hardware noise. It evaluates noiseless statevector energies at the returned parameters $\theta^*$ and at 40 perturbations $\delta\sim\mathcal{N}(0,10^{-6}I)$, computes the 95th percentile of $|E(\theta^*+\delta)-E(\theta^*)|/\|\delta\|$, and normalises by $\|H\|$. With $\tau=0.05/\sqrt{p+1}$, values above $2\tau$ fail in statevector mode and warn in shot-based mode; values between $\tau$ and $2\tau$ warn.

\textbf{L3 Execution consistency.} This oracle asks whether the optimiser kept its bookkeeping contract, e.g.\ that every reported iteration actually evaluated the objective. \orc{ExecutionConsistency} fails if an observed iteration reports $n_{\mathrm{fev}}\leq0$ or $n_{\mathrm{gev}}<0$. Because only negative gradient counts fail, a zero count, which is valid for gradient-free optimisers, passes. The circuit-stitching comparison is not implemented by this oracle and no campaign target uses circuit cutting.

\textbf{L4 Domain consistency.} These oracles ask whether results respect physics and match a trusted reference. \orc{PhysicsConsistency} applies three checks when the adapter exposes the required data: C1 compares each statevector energy with the smallest eigenvalue of the supplied full Hamiltonian; it is a hard, one-sided check, because an energy below that minimum beyond tolerance is impossible. C2 compares the expected particle (electron) number $\langle N\rangle$ with the declared target. As a first-moment check, it does not establish a definite particle number: a superposition of states with different particle numbers can have the target expectation. A leakage measure, $1-\langle\psi|\Pi_{N_e}|\psi\rangle$ with $\Pi_{N_e}$ the target-sector projector, is left to future work. C3 compares the goal unitary with the compiled circuit by thresholded process fidelity, when an adapter exposes both. \orc{Performance} compares the final energy with a reference; chemistry uses the $1.6$\mHa{} tolerance. The reference must be appropriate to the symmetry sector the program targets.

\textbf{Trajectory heuristic.} Trajectory monotonicity is separate from oracle verdicts. We inspect it only for gradient-based, exact runs, because gradient-free and shot-based optimisers may oscillate and logs may mix trial evaluations with accepted iterates. Anomalies are reported for triage and never change an oracle verdict. This distinction exposed the Aster logging defect, confirmed and fixed by its maintainers (Section~\ref{sec:faults}).

\textbf{Diagnostic.} \orc{TheoreticalHardnessLimits} returns \vund{} when the declared instance size exceeds 40 qubits. Its name reflects its motivation (hardness results for training variational algorithms~\cite{bittel_training_2021,korpas2025undecidable}); the check is a configurable size cutoff that triggers abstention, not a complexity-theoretic boundary, and cannot decide whether an instance is NP-hard or undecidable.

\subsection{Extensibility}\label{sec:ext}

Adapters convert target-specific artefacts into a common record containing whichever parameters, energies, gradients, evaluation counts, statevectors or circuits, Hamiltonian, and reference are available. The 15 adapters (one per campaign repository, Section~\ref{sec:mining}) are 8--187 lines (median 142), excluding blank lines, comments, and documentation headers. New targets can therefore reuse the oracles when their required observations are exposed. The optional Unified Trainability Risk Score, $\mathrm{UTRS}=\sum_iw_i\rho(\sigma_i)$, is configurable and no result in this paper depends on it.

\section{Evaluation Methodology}\label{sec:method}

Our evaluation first validates the oracles on faults designed to trigger them, then evaluates them on faults not designed for them. RQ1 (Section~\ref{sec:inj}) injects nine fault classes, each targeting one oracle, into 31 correct runs of the \texttt{qiskit-algorithms} reference VQE on H$_2$. RQ2 and RQ3 (Sections~\ref{sec:mining}--\ref{sec:tiers}) run the oracles on 331 configurations of 15 open-source VQE repositories with unknown faults. RQ4 (Section~\ref{sec:mut}) applies them to 164 mutants of two small VQE programs (H$_2$, LiH) from 16 operators fixed before any oracle ran, and compares them with output checking and relational testing. Section~\ref{sec:gates} first defines the gates every finding must pass. Every target is exercised through an adapter, and no third-party source is modified. 

\subsection{Three Verification Gates}\label{sec:gates}

Before an oracle output is admitted as a finding, its (adapter, configuration) pair must clear three gates. The gates are independent of the oracle predicates; they separate target fault detections from artefacts of our own adapters and oracle implementation, and they make explicit which parts of the process are automated and which rest on reviewer judgement.

\textbf{G1 (faithful execution).} The adapter must run the repository's own code and read its trace, not re-implement the algorithm. An automated lint flags every adapter that imports or instantiates an optimiser or an ansatz constructor; each flagged use must carry an allow-list entry that names the upstream code it passes to or transcribes. Nine adapters are clean. Six carry entries: QCE and timvlong pass the optimiser that the repository's API takes as an argument; qcs, QuantumVQE and VQEImplementation ship their optimisation loop as a script with no importable entry point, so their adapters transcribe it line by line, with line references; and the QP-VQE adapter makes the same \texttt{pybobyqa} call as the repository's multiprocessing worker. Each adapter's header documents its gate evidence. A pair that raises before producing a record is \texttt{ADAPTER\_FAILED}.

\textbf{G2 (determinism).} Paired runs under identical seeds must produce bit-identical or sub-$10^{-10}$-Ha-close final energies in statevector mode. This gate is fully automated: \texttt{analyze\_findings.py} compares the paired records and a divergence above the threshold is retained as a non-determinism finding rather than discarded.

\textbf{G3 (predicate alignment).} Each oracle must implement the property of Table~\ref{tab:oracles} under the proxy definitions of Section~\ref{sec:arch} and obey the conservative reporting policy. This is pinned by verdict tests on hand-constructed inputs with known severity, part of a 60-test suite, so alignment is reproducible rather than a matter of inspection. The suite also covers adapters, the G1 lint and batch runs.

In summary, G2 and G3 are fully systematic (a script and a test suite); G1 combines an automated lint with a documented allow-list, applied uniformly across all 15 adapters. G2 is exercised by 21 paired-seed configurations in 12 adapters.

\subsection{Mining and Target Selection}\label{sec:mining}

Following the mining protocol of~\cite{bensoussan2026taxonomy}, we queried the GitHub GraphQL API on 15 January 2026 with the terms ``VQE'', ``VQA'', ``Variational Quantum eigensolvers'' and ``Variational Quantum algorithm'', kept repositories with at least 10 commits that had been pushed to in the previous two years, and deduplicated by name and owner. One author then classified each repository manually, without cross-checking, against three inclusion criteria: executable code, maintenance and runnable documentation. Of 645 unique repositories, 68 were highly relevant and 25 entered the registry. Fifteen form the primary adapter set, spanning the four main SDK ecosystems (Qiskit, PennyLane, Cirq, OpenFermion) and four problem domains (chemistry, spin models, Ising chains, generic Hamiltonians); of the other ten, three pin an older Qiskit major version that needs a separate environment, six were not integrated because of heavy dependency stacks, notebook-only drivers or limited added diversity, and one is out of scope (quantum machine learning rather than VQE). The queries, filters, run metadata, relevance triage and per-repository decisions are in the replication package. We implemented one adapter per repository, which runs its VQE implementation and extracts the execution information the oracles require. The \texttt{sidrichards\_vqe} adapter runs in a separate environment, as its \texttt{numpy<2}/\texttt{jax} pin conflicts with ours (a deployment-portability finding).

\subsection{Configuration Tiers and Finding Categorisation}\label{sec:tiers}

Each adapter runs under two tiers: a sandbox tier (3--18 short configurations) that reproduces the shipped example (the repository's own demo) and stresses one dimension at a time (depth, shots, optimiser, seed, geometry), with at least one paired-seed configuration for G2, and a long-form tier that sweeps depth, optimiser and Hamiltonian parametrisation. The corpus holds 109 sandbox and 222 long-form configurations, the campaign's 331 pairs. Every output that clears G1--G3 is tagged as algorithmic, API drift, doc-static (manual-only, never counted) or deployment portability, so that every counted fault has an explicit type and location and fault density is not inflated.

\subsection{Fault-Injection Benchmarks (RQ1)}\label{sec:inj}

\textbf{Subject and control pool.} Validating an oracle needs a subject whose correct behaviour is known, so that every flag can be attributed to the injected fault: the \texttt{qiskit-algorithms} reference VQE is a widely used implementation, and H$_2$ is the standard VQE benchmark, with exact energies at every bond length (STO-3G basis, Hartree--Fock state, \texttt{ExcitationPreserving} ansatz, COBYLA). Running it at six bond lengths, with two depths and three seeds, gives 36 runs. A run enters the control pool if and only if its final energy lies within chemical accuracy of FCI; no oracle verdict is consulted, so selection is independent of the oracles under test. The pool holds 31 of these 36 configurations. These controls use exact statevector simulation. To exercise \orc{StatisticalQuery} in this controlled predicate test, each record carries a nominal metadata budget of $10^8$ shots under the oracle's term-wise sampling model; no physical or simulated shots are drawn for these statevector runs. Fault F9 lowers this declared metadata budget. Thus RQ1 tests the declared-budget predicate, not the fidelity of an actual shot-based backend.

\begin{table}[t]
\begin{minipage}[c]{0.27\textwidth}
\caption{Injected fault classes: mechanism, RQ1a (targeted) regime and RQ1b (threshold-agnostic) range, log-uniform except F8 (uniform).}
\label{tab:faults}
\end{minipage}\hfill
\begin{minipage}[c]{0.70\textwidth}
\centering\scriptsize
\setlength{\tabcolsep}{3pt}
\begin{tabular}{@{}lllll@{}}
\toprule
& Target & Mechanism & RQ1a regime & RQ1b range\\
\midrule
F1 & PhysC & cached reference raised by $\delta$ & $\delta\in[0.1,1]|E_0|$ & $[10^{-9},1]$\Ha\\
F2 & PhysC & probability $\varepsilon$ leaked to a wrong-$N$ state & $\varepsilon=1$ (final) & $[10^{-9},1]$, any iter.\\
F3 & Perf & reported energy shifted by $\pm\Delta$ & $+[2,20]\tau$ & $[10^{-7},1]$\Ha\\
F4 & ExecC & $n_\text{fev}=0$ (silent drop) & one iteration & $[1/n,1]$ of iters.\\
F5 & GradOpt & gradients flattened to $g$ & $[10^{-30},10^{-20}]$ & $[10^{-30},1]$\\
F6 & Expr & ansatz contracted by $\lambda$ & $\lambda=0$ & $[10^{-6},1]$\\
F7 & NoiseR & sensitivity amplified by $s$ & $\theta\cdot[10,200]\|H\|$ & $[1,10^4]$ at $\theta^*$\\
F8 & THL & declared size $n$ & $[60,200]$ & $[4,200]$\\
F9 & SQ & declared shots per circuit & $M_\text{req}/[10,10^3]$ & $[10,10^8]$\\
\bottomrule
\end{tabular}
\end{minipage}
\end{table}

\textbf{Fault classes.} Each of the nine classes (Table~\ref{tab:faults}) is a single localised corruption designed against one oracle. In RQ1a, magnitudes are drawn from the regime the fault is meant to trigger, so the benchmark tests whether each oracle implements its predicate. In RQ1b, the same mechanisms are used, but magnitudes are drawn log-uniformly over wide ranges fixed \emph{a priori} from the physics of each fault, spanning benign to severe, and sites are uniform. No range is derived from an oracle threshold; thresholds enter only the analysis. A fault counts as detected if its targeted oracle returns \vfail, \vwarn{} or \vund. All instances are scored by the full suite under a fixed master seed.

\subsection{Mutation Analysis (RQ4)}\label{sec:mut}

RQ4 evaluates the oracles on faults designed independently of them. Independence rests on the operators' origin: they are taken from quantum mutation tools and an empirical HQC fault taxonomy rather than from oracle predicates, and all were fixed before any oracle ran on them.

\textbf{Programs under test.} The RQ1 reference VQE (Hartree--Fock state, \texttt{ExcitationPreserving} ansatz) on two molecules: H$_2$/STO-3G (4 qubits, 24 parameters) and LiH/STO-3G with a frozen core and two electrons in three orbitals (6 qubits, 48 parameters), whose reference is the minimum of the two-electron sector. Each runs in two variants: COBYLA, recording the best-so-far trace (six H$_2$ and three LiH bond lengths), and L-BFGS-B with central finite-difference gradients, recording accepted iterates and their gradients (three and one). To afford the thousands of runs that relational checks need, the programs evaluate states on a compact statevector simulator that matches qiskit to $10^{-15}$. A base program is admitted if and only if its unmutated run reaches chemical accuracy, without consulting any oracle; 12 of the 13 are.

\textbf{Mutation operators.} Sixteen operators (Table~\ref{tab:mutation}) cover four fault sites. Five circuit operators follow the gate-level operators of quantum mutation tools~\cite{mendiluze_muskit_2021,fortunato_mutation_2022}: delete, replace or insert a gate, swap a gate's qubits, and reuse another gate's parameter. Three operators corrupt the Hamiltonian the program reads; one lowers the shot budget; and seven mutate the classical loop along the fault categories of the empirical taxonomy~\cite{bensoussan2026taxonomy}: a starved budget, returning the last rather than the optimiser's point, an objective sign error, a stale energy cache, a missing evaluation counter, returned parameters that do not match the returned energy, and a mis-scaled gradient. Each operator is applied once per admitted program at a seeded site (the shot operator to COBYLA programs, the gradient operator to L-BFGS-B programs), so each of the 12 programs receives 15 mutants, 180 in all. A mutant is equivalent if its final energy, returned parameters and trace equal the original's: 16 are (12 qubit swaps on symmetric gates, and 4 last-point returns whose last point was the optimiser's).

\textbf{Detectors.} We compare the output check (\orc{Performance}), the process-level oracles (all others) and a relational baseline built from the relations used by metamorphic and differential quantum testing~\cite{abreu2022metamorphic,paltenghi2023morphq,wang2021qdiff}. It has four metamorphic relations: energy shift ($H+c\mathbb{1}$ must give $E+c$), energy scaling ($2H$ must give $2E$), depth (one more ansatz layer must not raise the energy) and seed invariance; and one differential check that swaps the optimiser. Every relation uses a chemical-accuracy tolerance, so the baseline is as strict as the output check. A detector \emph{kills} a mutant if one of its checks flags the mutant but not the unmutated program on the same input. This baseline is deliberately a fixed relational comparator,
not a reimplementation of QuCheck~\cite{pontolillo2026qucheck} or a representative proxy
for property-based testing.

\textit{Use of Generative AI.} Anthropic’s Claude was used to restructure the replication package into a more reusable, layered framework. ChatGPT (OpenAI) was used to review and refine the paper's wording. The authors reviewed and verified all content and retain full responsibility for its accuracy and integrity.
\section{Results}\label{sec:results}

\subsection{RQ1a: Do the Oracles Implement Their Predicates?}
\begin{figure}[tbp]
\centering
\setlength{\abovecaptionskip}{0pt}
\setlength{\belowcaptionskip}{0pt}
\setlength{\textfloatsep}{6pt}

\begin{minipage}[t]{0.38\textwidth}
\vspace{0pt}
\centering
\includegraphics[width=\linewidth, trim=10 12 10 3, clip]{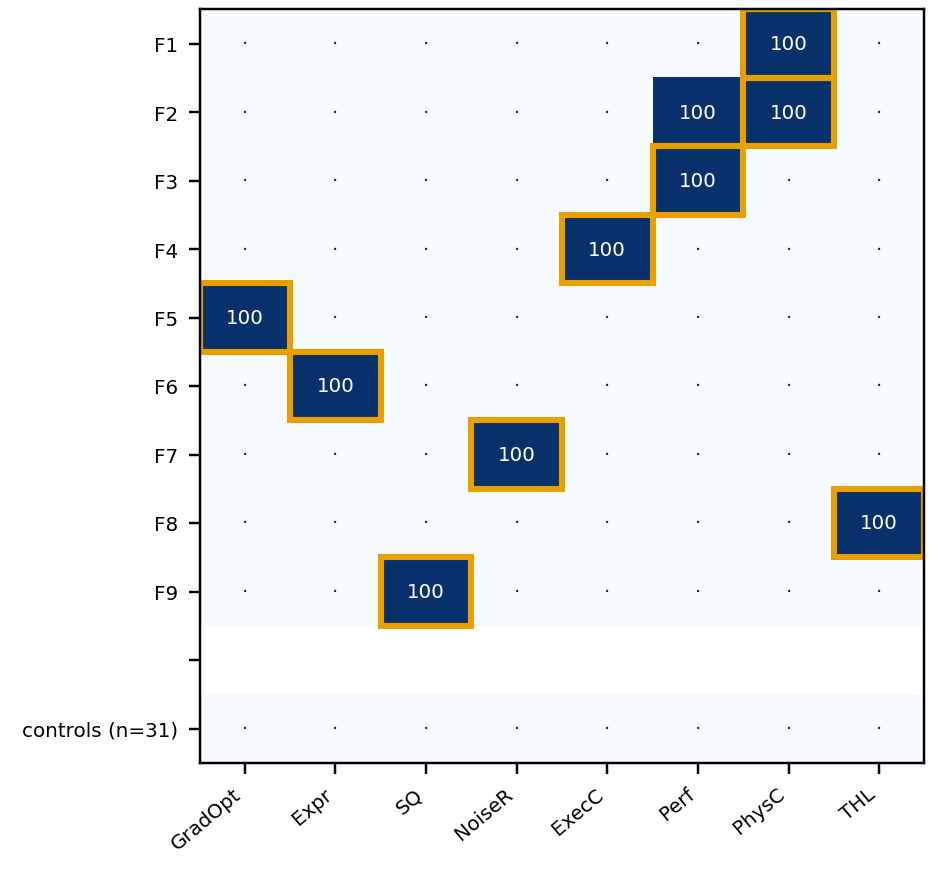}
\caption{RQ1a: Percentage of the 100 targeted instances of each fault class flagged by each oracle (gold: targeted oracle; bottom row: the 31 clean controls). The only off-target entry, F2$\to$\orc{Performance}, is causal.}
\label{fig:rq1a}
\Description{RQ1a detection matrix}
\end{minipage}
\hfill
\begin{minipage}[t]{0.58\textwidth}
\vspace{0pt}
\centering
\includegraphics[width=\linewidth, trim=12 14 10 56, clip]{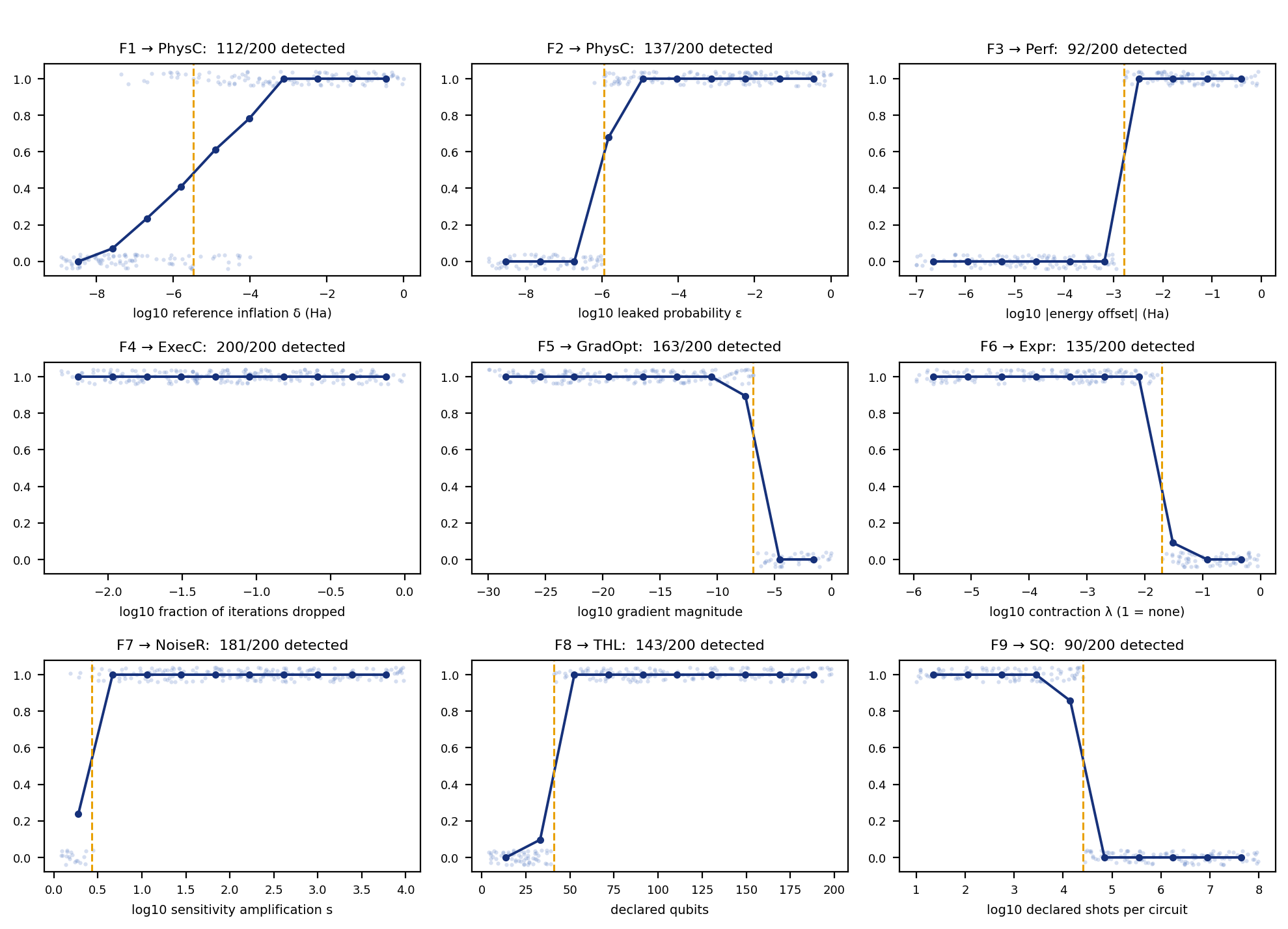}
\caption{RQ1b: Detection by the targeted oracle versus oracle-agnostic fault magnitude (points: instances; line: binned rate; dashed: empirical boundary).}
\label{fig:rq1b}
\Description{RQ1b detection curves}
\end{minipage}
\end{figure}

All 900 targeted injections are detected by their targeted oracle (100/100 per class; Wilson 95\% lower bound 96.3\%). No oracle flags any of the 31 clean controls; with 0/31, the 95\% upper bound on the false-flag rate is 11.0\%. This is what we mean by a ``clean diagonal'': each targeted oracle fires on every instance of its fault, and no oracle fires on the controls (Fig.~\ref{fig:rq1a}).

Two detections are deliberately not \vfail s. F5 raises a barren-plateau \vwarn, because a sampled gradient cannot certify an asymptotic statement, and F8 yields \vund, because no sound pass/fail verdict exists in that regime. The only off-target firing is causal: F2 installs a state with the wrong particle number, whose energy cannot match the reference, so \orc{Performance} fails as well.

An earlier version of the framework also fired \orc{PhysicsConsistency} sparsely off target (at most 9\% of a class). We traced this to a framework defect: an eigenvalue cache keyed by object identity, an identity that CPython reuses after garbage collection. We fixed the defect and added a regression test, and the spill-over disappeared. RQ1a establishes that each oracle implements its predicate. It does not measure detection power; that is the purpose of RQ1b.

\subsection{RQ1b: Detection under Threshold-Agnostic Injection}\label{sec:rq1b}

Threshold-agnostic injection (wide magnitude ranges, not trigger regimes) detects 1253 of 1800 instances (69.6\%; Table~\ref{tab:blind}, Fig.~\ref{fig:rq1b}), again with no false flag on the controls. Most instances are, by design, too small to matter; what the benchmark tests is \emph{where} detection starts.

% Tables 3 and 4 share one top float (side by side)
\begin{table}[t]
\begin{minipage}[t]{0.515\textwidth}
\caption{RQ1b: threshold-agnostic injection (200 instances per class). Boundary: the magnitude cut that best separates detected from undetected instances; Agree.: fraction of instances it classifies correctly.}
\label{tab:blind}
\centering\scriptsize
\setlength{\tabcolsep}{2.6pt}
\begin{tabular}{@{}llrcrrrr@{}}
\toprule
& Target & Det. & 95\% CI & Any & Boundary & Agree. & Off-tgt.\\
\midrule
F1 & PhysC & 112 & [49.1, 62.7] & 112 & $3.4\times10^{-6}$ & 87.5\% & 0\\
F2 & PhysC & 137 & [61.8, 74.5] & 137 & $1.1\times10^{-6}$ & 99.5\% & 3\\
F3 & Perf & 92 & [39.2, 52.9] & 92 & $1.6\times10^{-3}$ & 100\% & 0\\
F4 & ExecC & 200 & [98.1, 100] & 200 & -- & 100\% & 0\\
F5 & GradOpt & 163 & [75.5, 86.3] & 163 & $1.4\times10^{-7}$ & 100\% & 0\\
F6 & Expr & 135 & [60.7, 73.6] & 181 & 0.02 & 100\% & 46\\
F7 & NoiseR & 181 & [85.6, 93.8] & 181 & 2.7 & 98.0\% & 0\\
F8 & THL & 143 & [64.9, 77.3] & 143 & 41 & 100\% & 0\\
F9 & SQ & 90 & [38.3, 51.9] & 90 & $2.5\times10^{4}$ & 100\% & 0\\
\midrule
\multicolumn{2}{@{}l}{Clean controls} & 0/31 & [0.0, 11.0] & -- & -- & -- & --\\
\bottomrule
\end{tabular}
\end{minipage}\hfill
\begin{minipage}[t]{0.455\textwidth}
\caption{Per-repository outcome. Anom.: trajectory anomalies (gradient-based exact runs; never a verdict); ADPT: \texttt{ADAPTER\_FAILED}. $^\dagger$QP-VQE has no reachable reference: \orc{Performance} is void and the other oracles pass or cannot run (Section~\ref{sec:faults}).}
\label{tab:adapters}
\centering\scriptsize
\setlength{\tabcolsep}{2.5pt}
\begin{tabular}{@{}lrrrrrr@{}}
\toprule
Repository & Cfgs & \vpass & \vfail & \vwarn & Anom. & ADPT\\
\midrule
\texttt{aml} & 29 & 0 & 29 & 0 & 0 & 0\\
\texttt{aster\_vqe} & 56 & 50 & 6 & 0 & 15 & 0\\
\texttt{ceo\_adapt\_vqe} & 4 & 4 & 0 & 0 & 0 & 0\\
\texttt{easy\_vqe} & 3 & 1 & 2 & 0 & 0 & 0\\
\texttt{fynnhufler\_vqe} & 18 & 11 & 7 & 0 & 4 & 0\\
\texttt{qce} & 12 & 0 & 11 & 1 & 0 & 0\\
\texttt{qcs} & 15 & 1 & 14 & 0 & 0 & 0\\
\texttt{qp\_vqe} & 29 & 29$^\dagger$ & 0 & 0 & 0 & 0\\
\texttt{quantum\_pipeline} & 34 & 0 & 34 & 0 & 0 & 0\\
\texttt{quantumvqe} & 37 & 35 & 2 & 0 & 0 & 0\\
\texttt{sidrichards\_vqe} & 28 & 20 & 5 & 0 & 0 & 3\\
\texttt{timvlong\_vqe} & 12 & 10 & 2 & 0 & 0 & 0\\
\texttt{vqe\_casscf} & 21 & 20 & 1 & 0 & 0 & 0\\
\texttt{vqeimplementation} & 6 & 3 & 3 & 0 & 1 & 0\\
\texttt{vqemulti} & 27 & 8 & 11 & 0 & 0 & 8\\
\midrule
Total & 331 & 192 & 127 & 1 & 20 & 11\\
\bottomrule
\end{tabular}
\end{minipage}
\end{table}

% merged into fig-rq1a.tex (side by side)

\textbf{Detection follows the declared predicates.} For each class, we report the best one-dimensional magnitude cut on the observed threshold-agnostic sample; it separates detected from undetected instances with 87.5--100\% in-sample agreement. This is a descriptive fit to these observations, not an out-of-sample estimate of threshold calibration. Where the threshold is expressed in the fault's own units, the empirical boundary coincides with it: energy offsets are detected from 1.64\mHa{} (chemical accuracy plus the run's residual error), declared sizes from 41 qubits (the configured threshold is more than 40), and the F2 boundary is consistent with the configured tolerance on the expected-particle-number deviation $|\langle N\rangle-N_e|$. Contract oracles behave as step functions (F4: 200/200); proxy oracles produce graded curves. F1 has the lowest agreement (87.5\%) because its boundary depends on each run's residual error: a lying reference becomes visible only once it rises above the energy the run actually reached.

\textbf{Threshold-agnostic injection exposed a weak proxy.} Our first gradient proxy used a purely relative threshold. That threshold is scale-invariant, so uniformly vanishing gradients were flagged only at numerical zero (boundary $10^{-19}$). Adding a floor relative to $\|H\|$ (Table~\ref{tab:oracles}) raises detection on the identical 200 instances from 76 to 163 (boundary $1.4\times10^{-7}$), without any false flag.

\textbf{Off-target flags are rare and explained.} \orc{NoiseRobustness} co-fires on 46 contracted-ansatz instances (F6), because contraction changes the landscape it probes. \orc{Performance} co-fires on 3 leakage instances (F2) located at the final iteration.

\begin{answerbox}\textbf{RQ1 answer.} Every oracle implements its predicate: 900/900 targeted faults are detected with 0/31 false flags. Under threshold-agnostic injection, detection (1253/1800) is governed by the declared thresholds, not by knowledge of the faults, and the benchmark revealed one scale-invariant proxy and validated its fix.\end{answerbox}

\subsection{RQ2: Faults in Real Repositories}\label{sec:rq2}

RQ2 runs 331 pairs, each one configuration of one repository executed through its adapter (Section~\ref{sec:tiers}); 11 raise before producing a record and are tracked as \texttt{ADAPTER\_FAILED}: configuration-name drift, a removed PennyLane keyword, \texttt{NotConvergedError} at the shipped cap, and \texttt{None}-divisions in shot statistics. The 320 admitted records yield 127 \vfail, 1 \vwarn-only and 192 \vpass{} records (Table~\ref{tab:adapters}), with failures in 13 of the 15 repositories. They also carry 20 trajectory anomalies, all in gradient-based exact runs. Evaluated on every run, the monotonicity check would flag 71 records, but 51 of them are gradient-free or shot-based runs, whose oscillation is expected (Section~\ref{sec:arch}). \orc{Performance} verdicts on QP-VQE are void, because its reference is unreachable by design (Section~\ref{sec:faults}). All counts are re-derived from the recorded traces and asserted by the package's verifier.

\subsection{The Faults Found}\label{sec:faults}

\begin{table*}[tbp]
\caption{The 14 upstream reports: finding and root cause, detecting oracle (layer), kind (Code, Configuration, Reproducibility, Instrumentation, Backend), and status. Issue links are omitted for double-blind review.}
\label{tab:issues}
\centering\scriptsize
\setlength{\tabcolsep}{2pt}
\begin{tabularx}{\textwidth}{@{}>{\raggedright\arraybackslash}p{2.25cm}X>{\raggedright\arraybackslash}p{1.45cm}>{\raggedright\arraybackslash}p{0.95cm}p{1.48cm}@{}}
\toprule
Repository & Finding and root cause & Oracle (layer) & Kind & Status\\
\midrule
svelury2/\allowbreak QP-VQE & all runs end at $-4.000$; we reported an optimiser trap 8.35\Ha{} above the XXZ ground state, but that state lies outside the parity sector the ansatz targets & Perf (L4) & Config. & Submitted\\
svelury2/\allowbreak QP-VQE & the objective returns a length-1 array, violating \texttt{pybobyqa}'s scalar contract; with NumPy $\geq$ 2.4 the shipped optimisation raises at its first evaluation & harness (G1) & Code & Submitted\\
straightchlorine/\allowbreak quantum-pipeline & \texttt{ExcitationPreserving} cannot reach chemical accuracy at any depth (gap $\approx$0.78\Ha); seed-0 runs not reproducible across invocations & Expr (L1), Perf, G2 & Config., Repro. & Fixed\\
Aster-99s/\allowbreak VQE\_\allowbreak Benchmark & non-monotone logged trajectories on runs with correct final energies; gradient and line-search evaluations logged with accepted iterates & trajectory heuristic & Instr. & Fixed\\
fynnhufler/\allowbreak Variational-Quantum-Eigensolver & QNG with SPSA gradients diverges (7.7\Ha) where parameter shift converges on the same Hamiltonian; unregularised metric inverse & Perf (L4) & Code & Fixed\\
Ostailor/\allowbreak Quantum\_\allowbreak Chemistry\_\allowbreak Simulation & shipped UCCSD demo on dibenzothiophene (14 qubits) ends 8.6\Ha{} above FCI; convergence hinges on the optimiser configuration & Perf (L4) & Config. & Submitted\\
TheIllusionist77/\allowbreak adaptive-measurement-locality & same-seed runs differ by $10^{-3}$--$10^{-2}$\Ha{} because shot-based gradients run on an unseeded device; LiH misses FCI at our capped 3- and 100-step budgets & Perf (L4), G2 & Repro. & Acknowledged\newline (fix promised)\\
abelcarreras/\allowbreak VQEmulti & PennyLane backend crashes (removed \texttt{analytic} keyword); qiskit--cirq results differ by 3.0--4.7\mHa & G1, Perf (L4) & Code, Backend & Fixed\\
IsolatedSingularity/\allowbreak Quantum-Chemistry-Eigensolver & all H$_2$ geometries miss chemical accuracy; the shot budget is below $M_\text{req}$; starved runs end above zero energy & Perf (L4), SQ (L1) & Config. & Fixed\\
7Abdoman7/\allowbreak easy\_\allowbreak vqe & shipped H$_3$ example misses FCI by 0.4--0.8\Ha; a starved budget can end at a positive energy & Perf (L4) & Config. & Submitted\\
NandanKP/\allowbreak VQEImplementation & step size 5.0 ends at $+0.52$\Ha{} (1.65\Ha{} above FCI); step size 0.05 also misses chemical accuracy at the shipped 21 iterations & Perf (L4) & Config. & Submitted\\
rylanmalarchick/\allowbreak QuantumVQE & fails only at the 5-iteration starvation point; beyond $\approx$50 steps convergence depends on the step size, not the step budget; $\sim10^{-6}$\Ha{} drift across invocations unless NumPy is seeded & Perf (L4) & Config., Repro. & Fixed\\
timvlong/\allowbreak VQE & LiH ends 20\mHa{} above FCI because SLSQP's iteration cap returns silently; rx-ansatz failure; $\sim10^{-8}$\Ha{} fixed-seed spread across invocations & Perf (L4), G2 & Config., Repro. & Submitted\\
mafaldaramoa/\allowbreak ceo-adapt-vqe & flag caused by a basis-alignment error in our adapter; corrected runs pass & NoiseR (L2) & -- & Retracted\\
\bottomrule
\end{tabularx}
\end{table*}

The 127 \vfail{} records re-trigger a smaller set of distinct root causes, not 127 independent defects. We grouped flagged records by repository, oracle, and root-cause signature, and retained one representative per signature that reproduces from a minimal driver. This yields 14 reports, which we filed with the 13 original repositories (Table~\ref{tab:issues}): six are fixed, one has a fix promised, and six await a response (treated as neither confirmation nor rejection); we retracted the ceo-adapt-vqe report after tracing its flag to a basis-alignment error in our adapter.

\textbf{A precision budget that cannot succeed (L1).} In QCE, all H$_2$ geometries miss chemical accuracy. A post-hoc \orc{StatisticalQuery} check, using the Jordan--Wigner Hamiltonian at each recorded geometry, gives $M_\text{req}$ between 4313 and 6792 shots per circuit: it fails the 4096 shots of our configurations at every geometry, warns at the repository's default of 10\,000, and passes at 50\,000. The failure is statistical, not algorithmic; starved-iteration runs even end above zero energy. The maintainers' fix documents a 3--10\mHa{} shot-noise floor at 10\,000 shots and recommends at least 50\,000, which matches the oracle's verdicts. The run at 1.95\,\AA{} lands 0.08\mHa{} from FCI and passes \orc{Performance}, yet \orc{StatisticalQuery} fails it and \orc{NoiseRobustness} warns: a correct output obtained below the precision budget is luck.

\textbf{An expressibility ceiling (L1).} In quantum-pipeline, the \texttt{ExcitationPreserving} ansatz misses chemical accuracy by 0.78--0.80\Ha{} at every depth. \orc{Expressibility} flags exactly these configurations as collapsed (mean pairwise fidelity 1.000: the ansatz prepares the same state for every parameter value), which isolates the ansatz, not the optimiser or the budget, as the binding constraint. Swapping in \texttt{RealAmplitudes} or \texttt{EfficientSU2} shrinks the error by one to two orders of magnitude yet still misses tolerance, and seed-0 runs are not reproducible across invocations (G2). The report is marked fixed.

\textbf{Fragile optima (L2).} The three \orc{NoiseRobustness} fails are iteration-starved Aster runs that halt 0.14--0.49\Ha{} above the reference. At such non-stationary points, a $10^{-3}$ parameter nudge moves the energy at first order, so the reported minimum is not reproducible.

\textbf{Wrong processes behind correct outputs.} On Aster, 22 of 43 long-form runs reach FCI within $10^{-9}$\Ha, yet 30--41\% of their recorded steps raise the energy by more than $10^{-10}$\Ha. The trajectory heuristic, which tolerates rises below 1\mHa, reports 15 Aster anomalies, all on runs within chemical accuracy, so no output check could reveal them. The maintainers confirmed the cause and fixed it: the energy log mixed gradient and line-search evaluations with the accepted iterates; it no longer contains gradient evaluations, and a new iterate-only trace is monotone for BFGS and L-BFGS-B. Re-running six configurations on the fixed version confirms it: the legacy log is anomalous in five, the new iterate trace in one, and no accepted BFGS step raises the energy. The remaining anomaly is an SLSQP iterate that rises by 113\mHa, a genuine non-descent step: an anomaly calls for triage and is never a verdict. A second process-level signal is non-determinism under fixed seeds (gate G2): of the 20 paired-seed configurations that produced both runs, 3 differ above floating-point noise.

\begin{table}[t]
\begin{minipage}[c]{0.43\textwidth}
\caption{RQ3 ablation over the 320 admitted records. \emph{Fired}: \vfail{} or \vwarn{}; \emph{Unique}: flagged by no other oracle (trajectory heuristic: anomalies on records with no verdict); \emph{Unique} \vfail: the record's only \vfail. The 6 \orc{NoiseRobustness} and \orc{Expressibility} \vfail s all coincide with \orc{Performance} \vfail s.}
\label{tab:ablation}
\end{minipage}\hfill
\begin{minipage}[c]{0.54\textwidth}
\centering\scriptsize
\setlength{\tabcolsep}{2.4pt}
\begin{tabular}{@{}lrrrrr@{}}
\toprule
Oracle & Ran & Fired & \vfail & Unique & Unique \vfail\\
\midrule
\orc{Performance} & 291 & 127 & 127 & 75 & 121\\
\orc{NoiseRobustness} & 121 & 50 & 3 & 1 & 0\\
\orc{Expressibility} & 121 & 3 & 3 & 0 & 0\\
\orc{PhysicsConsistency} & 170 & 0 & 0 & 0 & 0\\
\orc{GradientOptimization} & 4 & 0 & 0 & 0 & 0\\
\orc{ExecutionConsistency} & 320 & 0 & 0 & 0 & 0\\
\orc{TheoreticalHardnessLimits} & 320 & 0 & 0 & 0 & 0\\
\orc{StatisticalQuery} (post hoc) & 30 & 30 & 14 & -- & --\\
\midrule
trajectory heuristic (anomaly) & 98 & 20 & -- & 18 & --\\
\bottomrule
\end{tabular}
\end{minipage}
\end{table}

\textbf{Silent terminations.} Several reports share one pattern: the program stops without signalling failure. timvlong/VQE's LiH notebook hits SLSQP's iteration cap silently and ends 20\mHa{} above FCI; VQEImplementation and easy\_vqe return the last rather than the best energy, so users see a positive energy under a large step size or a starved budget. In fynnhufler's repository, three quantum-natural-gradient variants share Hamiltonian and hyperparameters, yet the SPSA variant diverges (7.7\Ha) where parameter shift converges, which localises the defect. \orc{Performance} flags all of them from the final energy; the recorded traces localise the cause.

\textbf{A classical--quantum interface defect (harness).} In QP-VQE, the quantum objective returns a shape-$(1,)$ array where \texttt{pybobyqa} requires a scalar. \texttt{pybobyqa} formats its log message eagerly, so with NumPy~$\geq$~2.4, where converting a size-1 array to a scalar became an error, the shipped optimisation raises a \texttt{TypeError} at its first evaluation; earlier NumPy versions only warn. The harness, not an oracle, exposed this defect; our adapter converts the value, so the campaign runs reflect the computation the repository intends.

\textbf{A wrong reference of our own.} QP-VQE also produced a report with a wrong reference. All 29 configurations end at $-4.000$ against the global ground energy of $-12.348$, so \orc{Performance} failed every run and we reported an optimiser trap. The reference was wrong: QP-VQE computes quasiparticle (excited) states, its hard-coded initial state is odd-parity, every ansatz gate preserves parity, and the global ground state is even-parity, so the program cannot reach it by design; the repository's own results report the same $-4.000$ over 6400 random starts. We void these 29 verdicts; the report awaits a response. The initial state is moreover an exact eigenstate ($E=-4$) whose eigenspace the ansatz never leaves, so the energy does not depend on the parameters: had gradients been logged, \orc{GradientOptimization} would have warned, but BOBYQA logs none. The same signature, an ansatz that cannot leave its initial sector, is a genuine defect in quantum-pipeline. What separates the two cases is the target sector, which only the program's specification can supply.

\begin{answerbox}\textbf{RQ2 answer.} The campaign contains 127 failing configuration records across 13 of 15 repositories. These records led to 14 upstream reports, one later retracted. Of the other 13, six are fixed and one is acknowledged with a fix promised. The recurring causes include infeasible shipped shot budgets, ansatz/configuration limitations, silent termination, interface defects, and reproducibility problems.\end{answerbox}

\subsection{RQ3: What Each Oracle Contributes}

Table~\ref{tab:ablation} reports, for every oracle, how many records it could analyse, how often it fired, and how many records no other oracle flagged. Trajectory anomalies are counted separately because they never change an oracle verdict. Beyond the final-output check, the campaign contains 19 additional process-related signals: 18 trajectory anomalies and one \orc{NoiseRobustness} warning. Fifteen Aster anomalies arose from a logging defect that the maintainers confirmed and fixed, on runs whose final energies all passed \orc{Performance}. The remaining signals are useful for triage, but they should not be read as 19 additional failing oracle verdicts.

Of the 128 records with a verdict, 75 are flagged by \orc{Performance} alone, 1 by \orc{NoiseRobustness} alone and 52 by several oracles; they are covered by \{\orc{Performance}, \orc{NoiseRobustness}\}. Elsewhere, the process-level oracles co-occur with \orc{Performance}, and their value is diagnostic: all three \orc{NoiseRobustness} and all three \orc{Expressibility} fails coincide with \orc{Performance} fails, and they turn ``the energy is wrong'' into a cause (a fragile optimum, a collapsed ansatz). Post hoc, \orc{StatisticalQuery} flags all 30 shot-based H$_2$ runs: none has the budget to certify chemical accuracy with margin (14 \vfail, 13 of them also \orc{Performance} fails, and 16 \vwarn).

Four oracles never produce a verdict in this population. \orc{GradientOptimization} could run on only 4 records, because few repositories log gradients. This has a cost: it would have warned on QP-VQE's parameter-independent energy, which no other oracle saw. \orc{ExecutionConsistency} found no contract violation, \orc{TheoreticalHardnessLimits} no intractable instance, and the hard invariants of \orc{PhysicsConsistency} no violation. RQ1 shows that each detects its target when the fault is present.

\begin{answerbox}
\textbf{RQ3 answer.}
With a trusted reference from the correct symmetry sector,
final-output checking identifies the failing repository
configurations; process-level checks primarily explain why
they fail. They also expose trace anomalies that final
energies conceal. Most notably, the Aster trajectory
heuristic identified a logging defect in runs whose final
energies passed the reference check. The maintainers
confirmed and fixed this defect. In the independent mutation study, process-level checks
additionally kill 31 mutants missed by both final-output
checking and the specified relational baseline.
Thus, the repository campaign demonstrates primarily
diagnostic complementarity, while mutation analysis
demonstrates complementary fault detection.
\end{answerbox}

\subsection{RQ4: Oracle-Agnostic Faults and a Relational Baseline}\label{sec:rq4}

\begin{table}[tbp]
\caption{RQ4: mutants killed per operator on H$_2$ and LiH (non-equivalent mutants only). \emph{Output}: \orc{Performance}; \emph{Process}: the other oracles; \emph{Relational}: four metamorphic relations and one differential check at chemical-accuracy tolerance. Equivalent mutants: Q-SWP 12 (all of them, hence no row), C-LST 4.}
\label{tab:mutation}
\centering\scriptsize
\setlength{\tabcolsep}{3.5pt}
\begin{tabularx}{\textwidth}{@{}llXrrrrr@{}}
\toprule
Op. & Cat. & Mutation & $n$ & Output & Process & Relational & Any\\
\midrule
Q-DEL & circuit & remove one two-qubit gate & 12 & 4 & 1 & 8 & 8\\
Q-REP & circuit & replace one RZ rotation by RY & 12 & 0 & 12 & 2 & 12\\
Q-INS & circuit & insert an X gate after the initial state & 12 & 12 & 12 & 3 & 12\\
Q-TIE & circuit & reuse another gate's parameter & 12 & 5 & 0 & 5 & 5\\
H-SGN & input & flip the sign of one Hamiltonian coefficient & 12 & 9 & 0 & 5 & 9\\
H-DRP & input & drop one Hamiltonian term & 12 & 11 & 0 & 5 & 11\\
H-SCL & input & scale one Hamiltonian coefficient by 1.1 & 12 & 8 & 0 & 1 & 9\\
M-SHT & measurement & estimate energies with 100 shots per term & 8 & 8 & 8 & 8 & 8\\
C-ITR & loop & cut the iteration budget to 5\% & 12 & 11 & 7 & 12 & 12\\
C-LST & loop & return the last evaluated point instead of the result & 8 & 0 & 0 & 1 & 1\\
C-NEG & loop & objective sign error (maximises the energy) & 12 & 12 & 0 & 8 & 12\\
C-STL & loop & stale cache: every third evaluation returns the previous energy & 12 & 11 & 6 & 12 & 12\\
C-CNT & loop & evaluation counter not recorded & 12 & 0 & 12 & 0 & 12\\
C-PRM & loop & returned parameters do not match the returned energy & 12 & 0 & 9 & 0 & 9\\
C-GRD & loop & gradient scaled by 1e-8 & 4 & 4 & 4 & 4 & 4\\
\midrule
\multicolumn{3}{@{}l}{All operators} & 164 & 95 & 71 & 74 & 136\\
\multicolumn{3}{@{}l}{False alarms on the 12 unmutated programs} & 12 & 0 & 0 & 6 & 6\\
\bottomrule
\end{tabularx}
\end{table}

Table~\ref{tab:mutation} reports kills on the 164 non-equivalent mutants. The oracle suite kills 128 (78\%): the output check alone kills 95 (58\%) and the process-level oracles (our six oracles other than \orc{Performance}) alone kill 71 (43\%). The specified relational baseline kills 74 (45\%), and the suite and baseline together kill 136 (83\%). No oracle flags any of the 12 unmutated programs, whereas this baseline raises false alarms on six: the depth relation fails on three correct programs, the shift relation on two, and seed invariance and the differential check on one each. At chemical-accuracy tolerance the two detectors therefore operate at different false-alarm rates. Raising each relation's tolerance to the largest violation it shows on a correct program, an in-sample calibration that favours the baseline, removes all six false alarms and leaves 71 kills (43\%); a single common tolerance leaves 37 (23\%). At a matched zero false-alarm rate the gap thus remains, although it concerns this baseline and these mutants, not relational testing in general. The two approaches are complementary: the baseline kills eight mutants missed by the suite, while process-level checks kill 31 mutants missed by both the output check and the baseline. The two molecules agree in direction but not in size: on H$_2$ the suite kills 81\% and the baseline 39\%; on the larger LiH program, 71\% and 57\%, with baseline false alarms on 3 of its 4 correct programs.

\textbf{What only the process reveals.} The process-level oracles kill 31 mutants that neither the output check nor the baseline detects. These faults leave a plausible output. The Q-REP gate replacement is detected 12/12 by \orc{PhysicsConsistency}'s expected-particle-number criterion and 0/12 by the output check; a missing evaluation counter (C-CNT) is detected 12/12 by \orc{ExecutionConsistency}; and returned parameters that do not match the returned energy (C-PRM) are detected 9/12 by \orc{NoiseRobustness}, because the resulting point is first-order sensitive. Across all mutants, \orc{NoiseRobustness} contributes 35 process-level kills, \orc{PhysicsConsistency} 24, \orc{ExecutionConsistency} 12, \orc{StatisticalQuery} 8 and \orc{GradientOptimization} 4. The trajectory heuristic flags 8 mutants, all also killed by another detector.

\textbf{What only a reference reveals.} Hamiltonian mutants are invisible to the process: the program optimises the wrong Hamiltonian consistently, so every invariant holds. The output check kills 28 of 36 and the process-level oracles none. The baseline kills 11, mostly through the differential check.

\textbf{What only relations reveal, and survivors.} The baseline kills 8 mutants that the suite misses, mostly through seed invariance; its strongest relations are the differential check (59 kills) and seed invariance (48), and scaling kills none. Twenty-eight mutants survive every detector, mostly deleted or tied gates (11), last-point returns (7) and corrupted coefficients on negligible terms (7).

\textbf{Without a reference.} The output check needs an exact reference, which is unavailable at scale. Without it, the process-level oracles and the baseline together kill 114 mutants (70\%), against 74 for the baseline alone.

\begin{answerbox}\textbf{RQ4 answer.} On the 164 non-equivalent mutants, the oracle suite kills 78\% with no false alarms on the 12 unmutated base programs. The particular relational baseline kills 45\% with false alarms on six base programs, and 43\% when calibrated to raise none; this concerns this baseline, not all metamorphic or differential testing. Process-level checks kill 31 mutants missed by both final-output checking and this baseline, while the baseline also kills eight mutants missed by the suite. An external reference remains important for faults that consistently alter the problem being solved.\end{answerbox}

\subsection{Sensitivity and Cost}\label{sec:sens}

\textbf{Decision thresholds.} Scaling the \orc{Performance} tolerance by 0.5, 1, 2 and 10 yields 140, 127, 106 and 89 failures, so 89 failures exceed ten times chemical accuracy (45 exceed a hundred times). \orc{NoiseRobustness} keeps its 3 \vfail s when $\tau$ is doubled (5 when it is halved). Trajectory anomalies change from 21 to 20 to 18 as the monotonicity tolerance moves from 0.1 to 1 to 10\mHa.

\textbf{Sampling parameters.} Varying the perturbation trials or expressibility samples from 10 to 160 leaves every verdict unchanged on the 31 controls and on 40 threshold-agnostic faulty instances per oracle. For $\sigma\in[3\times10^{-4},3\times10^{-3}]$, verdicts agree with the default in at least 95.8\% of cases, with at most one false flag. At $\sigma=10^{-2}$, 27 of the 31 controls are flagged: at a minimum the first-order term vanishes, so the second-order term, which grows with $\sigma$, dominates. We document $\sigma\leq3\times10^{-3}$ as the operating range.

\textbf{Other Hamiltonians.} On the 19 non-chemistry records with a valid reference, replacing chemical accuracy by 0.1\% or 1\% of $|E_\text{ref}|$ gives 7, 7 and 5 failures; the 7 are the same records under the absolute and the 0.1\% rule. The recorded traces do not store $H$, so this analysis scales by $|E_\text{ref}|$ rather than by the spectral width.

\textbf{Cost.} All oracles run post hoc on recorded traces, with no additional target executions or shots. On H$_2$, the suite takes 0.29\,s per run versus 3.9\,s for the VQE itself (7.4\%). \orc{Expressibility} and \orc{NoiseRobustness} take 135 and 137\,ms because they re-simulate the ansatz; \orc{PhysicsConsistency} takes 1.9\,ms, \orc{StatisticalQuery} 0.9\,ms, and every other oracle less than 0.1\,ms.

\section{Discussion}\label{sec:discussion}

\subsection{Transfer beyond VQE}\label{sec:qaoa}

We applied the unchanged domain-agnostic suite to QAOA~\cite{farhi2014qaoa} for MaxCut (12 runs, three six-node graphs, $p\in\{1,2\}$, two seeds, COBYLA). Only the \orc{Performance} tolerance changes, to 1\% of spectral width. The executing non-performance checks produce no flags on 72 checks; 12 additional gradient checks are skipped because COBYLA exposes no gradients (84 outcomes including skips). \orc{Performance} fails all 12 runs, whose approximation ratios are 0.58--0.86; at these depths this indicates an algorithmic limitation, not necessarily a software defect. Threshold-agnostic injection detects 149/210 instances. Reference lies are not detected (0/30) because the low-depth energy gap prevents a variational-bound violation. This demonstrates transfer within variational algorithms, not arbitrary HQC architectures.

\subsection{Implications for HQC Development}

Maintainers who responded confirmed the reports, underscoring the difficulty of validating hybrid workflows with current tooling. The findings suggest five practical checks: validate small instances against references from the correct symmetry sector; return the best result and expose optimiser termination status; log gradients and evaluation counts separately from trial evaluations; derive shot budgets from target precision; and test fixed-seed reproducibility. In this campaign, \orc{Performance} flagged all 127 failing records, gradients were available for only 4 of 320 admitted configurations, and 3 of 20 paired-seed configurations diverged beyond floating-point noise.

\section{Related Work}\label{sec:related}

\textbf{Quantum-program testing.}
Existing techniques include coverage-guided generation~\cite{wang_quito_2021}, gate-level coverage~\cite{fortunato_gate_2024}, specification reduction with projective measurements~\cite{oldfield_faster_2025}, metamorphic testing~\cite{abreu2022metamorphic,paltenghi2023morphq}, fuzzing~\cite{wang2018quanfuzz}, and differential testing~\cite{mckeeman_differential_1998,wang2021qdiff}. These approaches generate quantum-program inputs, exercise circuits, inspect quantum-state properties, or relate executions across inputs and platforms.

QuCheck provides property construction, input generators, preconditions, and assertions for property-based testing of Qiskit quantum programs. It evaluates its approach through mutation analysis on five quantum programs~\cite{pontolillo2026qucheck}. QuCheck is relevant to quantum-software testing, but it does not specifically target the hybrid quantum--classical optimisation workflow as an integrated testing subject. In particular, our concern is not only whether a quantum program satisfies a property, but whether the coupled circuit--measurement--optimiser loop behaves correctly throughout an optimisation run. We therefore regard QuCheck as complementary quantum-program testing work, rather than a direct baseline for our framework.

\textbf{Testing HQC software.}
Recent research has begun to address HQC software directly, revealing the need for testing techniques that account for interactions between quantum and classical components. Bensoussan et al.~\cite{bensoussan2026taxonomy} provide an empirical taxonomy of real HQC faults, grounded in repository mining and practitioner feedback. This work establishes the fault landscape that motivates our testing properties, but its primary contribution is fault characterisation rather than an executable runtime-oracle framework.

Failure-guided fuzzing for HQC programs~\cite{zhang2026failureguided} explores combinations of classical optimiser settings and quantum circuit parameters to locate failure-prone configurations. It uses non-convergence as a testing oracle and focuses on guiding input exploration towards problematic regions. Our approach addresses a complementary problem: once an HQC configuration executes, how can its optimisation process be assessed using the evidence recorded during that run?

The symmetry-oriented testing framework of Yamaguchi and Ishikawa~\cite{yamaguchi2026symmetry} is particularly relevant to variational algorithms. It introduces a commutator-based health check for symmetry consistency at each optimisation step and a variance-based acceptance check for the converged state. This demonstrates the value of checking VQA behaviour during optimisation rather than relying exclusively on final energies. Its focus is on symmetry-derived physical properties. Our framework complements this direction by covering a broader set of operational and algorithmic properties of the HQC loop, including gradient suppression, ansatz expressibility, sampling-budget adequacy, parameter sensitivity, optimiser evaluation contracts, and physics consistency.

\textbf{Mutation analysis and empirical fault studies.}
Quantum mutation tools include Muskit~\cite{mendiluze_muskit_2021} and Qiskit mutation testing~\cite{fortunato_mutation_2022}; later work uses mutants for test generation and studies operator effectiveness~\cite{wang_mutation-based_2022,usandizaga_which_2024}. We reuse gate-level operator families and add Hamiltonian, shot-budget, and classical-loop mutations to evaluate our oracles. Studies of quantum-platform and quantum-ML bugs~\cite{paltenghi_bugs_2022,zhao2023qmlbugs}, bug benchmarks~\cite{zhao_bugs4q_2022,campos_qbugs_2021}, and hybrid-fault taxonomies~\cite{bensoussan2026taxonomy,zappin2025hybrid} establish the practical relevance of faults at quantum--classical interfaces. Our repository campaign complements these studies with reproducible VQE-level findings and our mutation analysis evaluates whether process-level checks reveal faults that preserve plausible final outputs.

\textbf{Variational-algorithm theory.}
Results on barren plateaus~\cite{cerezo_cost_2021,wang_noise-induced_2021,larocca_diagnosing_2022} and training hardness~\cite{bittel_training_2021,korpas2025undecidable} motivate further checks. The current implementation operationalises only the properties in Table~\ref{tab:oracles}; the remaining results motivate future oracles rather than claims about checks already implemented.

\section{Threats to Validity}\label{sec:threats}

\textbf{Construct validity.} The oracles are finite-run proxies, not formal guarantees. Gradient suppression is measured on one trace rather than through ensemble variance or qubit scaling; expressibility uses 40 samples and a non-dimension-normalised low-fidelity cutoff. A pass returned when a heuristic is not applicable means not assessed. Parameter perturbation measures noiseless statevector sensitivity, not gate, readout, or decoherence noise. \orc{StatisticalQuery} assumes independent, ungrouped Pauli terms and equal shot allocation. The particle-number check uses only $\langle N\rangle$ and may miss leakage among sectors with the same first moment. The 40-qubit cutoff is an engineering abstention threshold, not a complexity-theoretic boundary. \orc{Performance} requires a reference in the target symmetry sector: we voided 29 QP-VQE verdicts after finding its global-ground-state reference unreachable from the odd-parity ansatz. When a spectral width cannot be computed, the implementation scales tolerance by $|E_{\rm ref}|$, which is not invariant to energy shifts.

\textbf{Internal validity.} Six adapters have documented G1 exceptions, including three that transcribe script-based loops; the package includes the lint and exception evidence. The earlier identity-keyed cache defect was fixed and regression-tested. TheIllusionist77's 29 failing records hold only at our capped budgets (3 and 100 steps; shipped: 1{,}000). RQ1 uses statevector runs with a nominal shot budget as metadata, so it evaluates the declared-budget predicate, not actual sampling accuracy. RQ1b magnitude cuts are descriptive and selected on the same observations used to assess their agreement. Repository relevance was classified by one author without cross-checking. Mutation families were fixed before evaluation but chosen by authors who knew the oracle design. The verifier checks archived evidence and re-runs the gradient-proxy comparison and G1 lint; it does not freshly rerun every repository campaign.

\textbf{External validity and reliability.} The repository campaign covers 15 public projects, mostly small chemistry instances; QAOA transfer uses 12 runs on three six-node graphs, and RQ4 uses two statevector programs of at most six qubits. The relational baseline is one implementation of four metamorphic relations and one differential check, not a representative sample of tools. At chemical-accuracy tolerance it raises six false alarms on 12 base programs; its matched zero-false-alarm calibration is fitted on the same 12 programs. We do not evaluate head-to-head against QuCheck. Our comparison
is therefore about the published testing abstractions and
observation targets, not relative effectiveness. The RQ4
results support complementarity only against the specified
relational baseline and mutant set; they do not establish
superiority over QuCheck or property-based testing in general. Effectiveness on large circuits, noisy hardware, and proprietary systems remains unestablished. The package includes 60 tests and a verifier with 94 assertions over archived results, plus scripts and environment instructions for independent reruns.

\section{Conclusion}\label{sec:conclusion}

We presented a trace-driven framework with seven runtime oracles and a structural abstention diagnostic for HQC optimisation. Across 15 VQE repositories, it identified 127 failing configurations and produced 14 upstream reports (13 standing, one retracted). On 164 non-equivalent mutants, the suite killed 78\% with no false alarms on 12 base programs; process-level checks uniquely killed 31 mutants missed by output checking and the relational baseline. These results support trace-based checks as complements to final-output oracles. The current proxies do not prove sector membership or hardware-noise robustness; evaluation on large noisy devices remains future work.

% \section*{Use of Generative AI} Anthropic’s Claude was used to restructure the replication package into a more reusable, layered framework. ChatGPT (OpenAI) was used to review and refine the paper's wording. The authors reviewed and verified all content and retain full responsibility for its accuracy and integrity.

\clearpage

\section*{Data Availability}
The replication package is available \href{https://zenodo.org/records/25476827}{here}. It contains the oracle framework and its 60 tests, the 15 adapters with their configuration registries and G1 lint, the recorded campaign corpus, scripts for the RQ1--RQ4 experiments and the sensitivity, cost, and QAOA analyses, 14 upstream reports (13 with runnable reproducers), and \texttt{verify\_claims.py}. The verifier checks 94 claims against the archived result files and re-runs the like-for-like gradient comparison and G1 adapter lint; it does not re-execute every external repository campaign. The package includes the scripts and environment instructions required for full reruns. Issue links are omitted for double-anonymous review.

\bibliographystyle{ACM-Reference-Format}
\bibliography{refs}

\end{document}